\documentclass[aps,prl,reprint,nofootinbib,longbibliography,floatfix,nobalancelastpage]{revtex4-2}
\usepackage{amsmath,amssymb,graphicx,microtype,capt-of}
\usepackage[colorlinks=true,linkcolor=blue,citecolor=blue,urlcolor=blue]{hyperref}
\newcommand{\kB}{k_{\mathrm B}}
\newcommand{\rgas}{\rho_{\rm gas}}

\hypersetup{pdftitle={When Every Bond Is Formed: Condensation by Counting Partners},pdfauthor={Xin Guan and Youshen Wu}}
\AtBeginDocument{\setlength{\bibsep}{0pt}\setlength{\textfloatsep}{12pt}\setlength{\dbltextfloatsep}{12pt}} 
\begin{document}
\title{When Every Bond Is Formed: Condensation by Counting Partners}
\author{Xin Guan}
\author{Youshen Wu}
\email[Corresponding author: ]{wuyoushen@mail.xjtu.edu.cn}
\affiliation{MOE Key Laboratory for Nonequilibrium Synthesis and Modulation of Condensed Matter, School of Physics, Xi'an Jiaotong University, Xi'an 710049, China}
\begin{abstract}
Entropy can condense matter, but exact theories are rare. On a Bethe lattice, we solve exactly a model of particles that bind via multiple arms, like colloids linked by DNA. Once every arm is bound, energy plays no role, and only the choice of partners matters. Two arms are enough to condense a liquid. Cooling does not empty the gas, because small clusters can leave the liquid with every arm bound. In continuous space, the liquid is sparse and porous, since each arm pulls inward as strongly as one ideal-gas particle pushes outward. Simulations with and without a lattice confirm this.
\end{abstract}
\maketitle

\onecolumngrid
\vspace*{-0.5\baselineskip}
\noindent\begin{minipage}{\textwidth}
\centering
\includegraphics[width=0.86\textwidth]{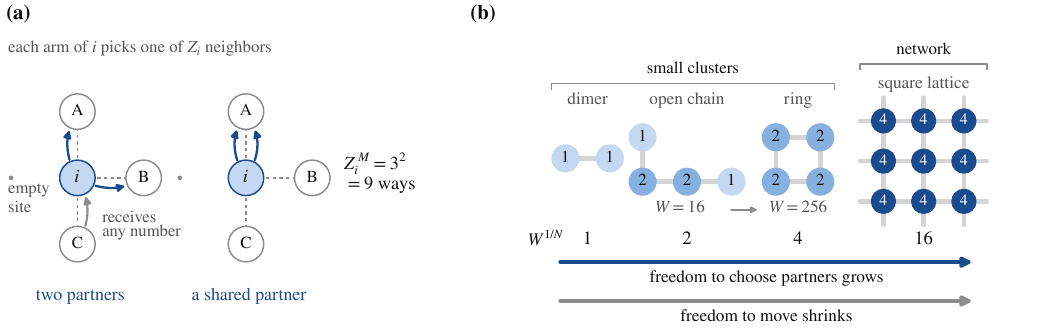}
\captionof{figure}{Counting at fixed binding energy. (a)~Each of the $M$ arms of particle $i$ (blue; here $M=2$) picks one of $Z_i$ occupied neighbors (dashed lines), which gives $Z_i^M$ ways. Two arms may share a partner, and a particle may receive any number of arms (gray). (b)~Two-arm structures with the same bond energy per particle. Lines join neighbors; numbers in the disks are $Z$. $W=\prod_iZ_i^2$ counts the ways to choose all partners, $W^{1/N}$ the ways per particle.}
\label{fig:count}
\end{minipage}
\par\addvspace{\textfloatsep}
\twocolumngrid

Entropy is often associated with disorder, yet it can also create order and bring particles together. Hard rods align because alignment gives them room to move~\cite{onsager1949}, hard spheres crystallize for a similar reason~\cite{alder1957}, and large particles aggregate when this leaves more space to small ones~\cite{asakura1954}. Bonds add another source of entropy, namely the number of ways to connect. This entropy condenses droplets linked by polymers~\cite{zilman2003}, colloids that carry DNA or other sticky polymers~\cite{bozorgui2008,martinez2010,dnaentropy}, and associative polymers~\cite{networks,rovigatti2022,cappa2025,xu2020,zhang2021}.

While the phenomena are rich, exact theories remain few. Mixtures of large and small particles~\cite{frenkel1992} and droplets linked by freely moving polymers~\cite{zilman2003} can be mapped onto Ising-type models, in which neighbors attract in pairs. Particles that keep their own arms are more difficult to treat. Simulations have shown that the disorder of their bonds condenses them although every arm is bound in the gas and in the liquid alike~\cite{bozorgui2008,martinez2010}, and that some gas remains however strong the bonds are~\cite{martinez2010,zhang2021}. A corresponding exact theory has been lacking.

Here we present an exactly solvable model for this class of entropic condensation, which we call condensation by choice. Each particle keeps its own arms, and each arm binds one neighboring particle, its partner, but can switch to another [Fig.~\ref{fig:count}(a)]. The solution is exact on the Bethe lattice, which has no loops, and simulations extend its results to the simple cubic lattice and to continuous space. Once every arm is bound, all structures have the same energy and differ only in the number of ways to choose the partners. This number can be counted exactly, in the spirit of Pauling's count for the hydrogen bonds of ice~\cite{pauling1935}. The count leads to three fundamental insights. First, two arms are enough to condense the particles. Second, the amount of gas that remains is set by the number of arms and not by the strength of the bonds. Third, an arm with many partners in reach pulls the liquid together as strongly as one ideal-gas particle pushes it apart.

\textit{Counting the choices}---The idea can be illustrated with four particles that have two arms each. In an open chain they have 1, 2, 2 and 1 neighbors, so that their arms can be assigned in $1^2\cdot2^2\cdot2^2\cdot1^2=16$ ways. If the same particles are folded into a square, this number rises to $(2^2)^4=256$, although all eight arms are bound in both cases [Fig.~\ref{fig:count}(b)]. More neighbors mean more choices.

\begin{figure*}[t]
\centering
\includegraphics[width=0.90\textwidth]{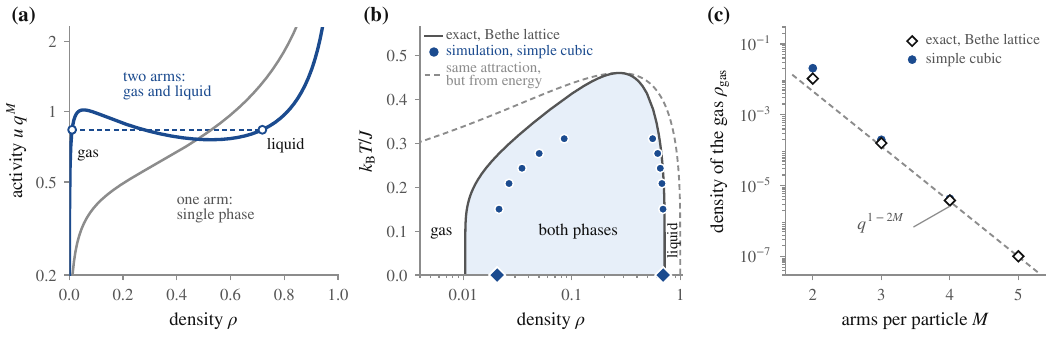}
\caption{Two arms condense, and cooling does not empty the gas ($q=6$). (a)~Exact solution on the Bethe lattice: activity versus density. With two arms the curve has a loop, and a gas and a liquid coexist at equal pressure (circles). (b)~Coexisting densities on cooling for two arms with bond energy $J$: exact solution (line) and simulations on the simple cubic lattice (circles; diamonds, every arm bound). Rings of particles, absent on the tree, make the simulated gas about twice as dense. Dashed, the same attraction from energy instead of entropy. (c)~Density of the gas versus arm number with every arm bound, and Eq.~(\ref{eq:law}) (dashed). With two, three and four arms dimers hold about 16, 59 and 82\% of the gas on the simple cubic lattice.}
\label{fig:gas}
\end{figure*}

In general, we place the particles on a lattice whose sites have $q$ neighbors. Each of the $M$ arms of a particle selects one partner among its $Z_i$ occupied neighbors, which gives $Z_i^M$ ways. Several arms may share a partner, as in colloids that carry many more receptor strands than arms. The arms choose independently, so that the numbers multiply, and an arrangement of $N$ particles has the exact statistical weight
\begin{equation}
u^N\prod_{i=1}^{N}Z_i^{M},\qquad Z_i\ge1 ,
\label{eq:clf}
\end{equation}
where the activity $u$ sets the density and absorbs the energy of the bonds, which is the same for every particle. The condition $Z_i\ge1$ ensures that every arm is bound. The model thus contains neither an energy nor a temperature, and if the particles gather, they do so only because their arms then have more partners to choose from. Derivations and methods are given in the End Matter and the Supplemental Material~\cite{supplement}.

\textit{Gas or liquid}---There are two competing ways to satisfy every arm. The particles can form small clusters, the simplest of which is the dimer. A dimer moves freely through the whole volume, but its arms have no choice, since each has a single possible partner. Alternatively, the particles can join an extended network, in which each arm chooses among up to $q$ neighbors, but must then stay together. The clusters form the gas and the network forms the liquid.

Since every arm is bound in both, what matters is how much more choice the network offers than a small cluster. This margin of choice competes with the freedom to move that the particles give up when they join the network, and the question is how many arms the network needs to win.

\textit{It takes two arms}---An exact answer can be given on the Bethe lattice, a tree on which every site has $q$ neighbors. If the tree is cut at any site, it falls into independent branches that all look alike, so that the sum over all arrangements reduces to closed formulas for any number of arms (Appendix~A). For two arms the activity fits into one line. With $d=q-1$,
\begin{equation}
u=\frac{x(1+x)^2\big[1+(3d+1)x+d^2x^2\big]^d}{\big[1+(3d+2)x+q^2x^2\big]^q}.
\label{eq:solution}
\end{equation}
The variable $x$ is the weight of a branch that begins with a particle, relative to one that begins with an empty site.

\begin{figure*}[t]
\centering
\includegraphics[width=0.90\textwidth]{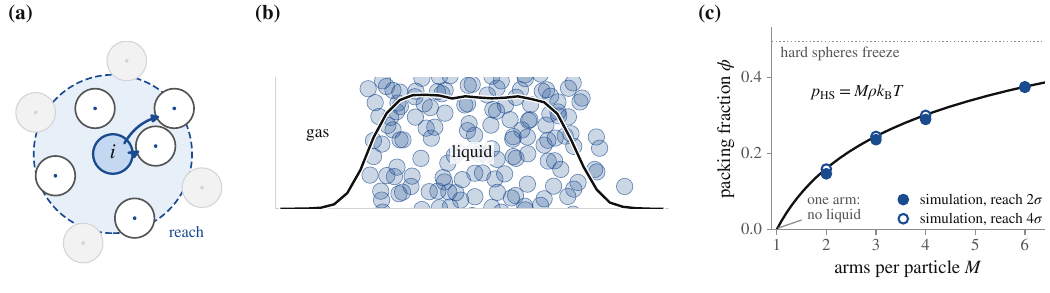}
\caption{Hard spheres of diameter $\sigma$ condense without a lattice. (a)~An arm binds any particle whose center lies within its reach. (b)~Slice of a simulation box with two-arm particles of reach $2.2\sigma$: a liquid next to a nearly empty gas. Line, mean density profile. (c)~Packing fraction of the liquid: Eq.~(\ref{eq:liquid}) (line) and simulations (circles). Dotted, hard spheres freeze.}
\label{fig:liquid}
\end{figure*}

As Fig.~\ref{fig:gas}(a) shows, for one arm the activity rises monotonically, so that each activity belongs to a single density and the particles never condense, however many neighbors a site has. With two arms the activity rises, falls and rises again as soon as a site has at least four neighbors. Two densities, a gas and a liquid, then share the same activity and pressure. The freedom to choose partners is thus sufficient to condense matter.

Fundamentally, if the density of evenly spread particles is doubled, each particle has half the volume and loses the entropy $\kB\ln2$, whereas each arm has twice as many partners and gains $\kB\ln2$. The first arm compensates for the loss of volume; the second provides a net gain, driving condensation. Particles left behind form small clusters, the gas, as every arm needs a partner.

The exact solution allows us to quantify this contest. As in the freezing of hard spheres, it is the entropy of the whole system that drives the transition, and not that of the particle that joins the liquid. With two arms and six neighbors, this particle gains $2.47\,\kB$ in choice but loses $2.78\,\kB$ in freedom to move, because the gas is not evenly spread: in small clusters its particles bind every arm and still move freely. However, it also frees space, since a particle takes up 96 sites in the gas and fewer than two in the liquid. The remaining gas expands into this space and gains the missing $0.31\,\kB$, which balances the two phases. In a denser gas the gain prevails, and the particles condense.

\textit{A gas that cooling does not empty}---In an ordinary fluid a particle has to pay energy to leave the liquid. Since this becomes ever less likely on cooling, the coexisting gas empties. Here, by contrast, no energy has to be paid. A pair of particles can leave the network as a dimer with all of its arms bound, and larger clusters can do the same. They lose only the margin of choice, which does not depend on temperature. The density of the gas therefore levels off once all bonds are formed [Fig.~\ref{fig:gas}(b)].

The limiting value follows from a simple argument. With many arms almost all sites of the network are occupied, and each contributes the weight $u\,q^M$, that is, the activity times the choices of $M$ arms among $q$ neighbors. The gas is almost empty, with weight one per site. The phases coexist at the activity $u_*$ at which these weights, and hence the pressures, are equal, so that $u_*\,q^M\approx1$. A dimer has the weight $u_*^2$, because none of its arms has a choice. It holds two particles and can take $q/2$ places per site, one on each bond of the lattice. The density of the gas is therefore $q\,u_*^2$, or
\begin{equation}
\rgas\approx q^{\,1-2M}.
\label{eq:law}
\end{equation}

This law contains neither the temperature nor the bond energy, and it has no adjustable parameter. It expresses the margin of choice arm by arm: each of the $2M$ arms of a dimer would have $q$ choices in the network but has one in the dimer, and thus contributes a factor $1/q$. The remaining factor $q$ counts the directions in which one partner can lie from the other. With six neighbors and three arms, the law leaves one particle on approximately 7800 lattice sites in the gas. In the exact solution larger clusters bring this to one on 6300.

On the simple cubic lattice, with six neighbors and many closed loops, simulations again show a gas and a liquid (Appendix~B). With two arms and every arm bound, the exact solution for the tree gives their activity at coexistence to 0.1\% and the density of the liquid to 3\%. On cooling, the density of the gas levels off [Fig.~\ref{fig:gas}(b)]; at $\kB T/J=0.15$ it is within 4\% of its limit. As arms are added, this limit rapidly approaches Eq.~(\ref{eq:law}): it is 4.5 times the law for two arms, where larger clusters dominate, and 1.2 times for four [Fig.~\ref{fig:gas}(c)]. On the triangular lattice, where clusters close into triangles, the arms have a choice in the gas as well, and a third arm is needed to condense the particles.

\textit{A sparse, porous liquid}---To determine the density of the liquid, we leave the lattice and consider hard spheres of diameter $\sigma$, each with $M$ arms that bind any partner within their reach [Fig.~\ref{fig:liquid}(a)]. The argument that explains the need for two arms also gives the density. On compression, an arm that sees many partners gains as much entropy as one ideal-gas particle loses. It then pulls inward as strongly as one such particle pushes outward, as in mean-field theories of associating polymers~\cite{semenov1998}. Since the coexisting gas exerts almost no pressure, the liquid settles at the packing fraction $\phi$ at which hard spheres push $M$ times harder than an ideal gas,
\begin{equation}
\frac{p_{\rm HS}(\phi)}{\rho\,\kB T}=M ,
\label{eq:liquid}
\end{equation}
where $p_{\rm HS}$ is the pressure of hard spheres at the density $\rho$. This balance becomes exact when the arms reach far (Appendix~C). More arms make the liquid denser.

With two arms the spheres fill only 16\% of the volume, compared with almost half in an ordinary liquid near freezing. An arm needs partners within reach, but no contacts. Because so few arms pull, large voids persist between the spheres, and the liquid is sparse and porous. The same balance explains why the liquid on a lattice is much denser [Fig.~\ref{fig:gas}(b)]: a lattice gas resists compression weakly until it is almost full (Sec.~S5).

In simulations (Appendix~C), spheres with two arms that reach about two diameters separate into a gas and a liquid without any lattice [Fig.~\ref{fig:liquid}(b)]. For two to six arms, we also followed the liquid alone, at nearly zero pressure. Its density agrees with Eq.~(\ref{eq:liquid}) within 10\% at this reach, and within 1\% from a reach of three diameters on [Fig.~\ref{fig:liquid}(c)].

\textit{Experimental signature}---Our theory predicts a clear signature in the gas. Suitable candidates (Appendix~D) are nanocrystals that carry a fixed number of DNA strands~\cite{zanchet2001} and change partners by strand displacement, which does not require a bond to break first~\cite{rogers2015}. When their suspension is cooled, the gas that coexists with the liquid first becomes more dilute, as in any fluid. Once every arm is bound, its concentration stays constant, although further cooling still strengthens the bonds. For \mbox{10-nm} particles with two arms that reach two diameters, our simulations give about 2~$\mu$M, two hundred times less than in the liquid.

\textit{Outlook}---Strong binding is usually the regime in which theory becomes difficult. Here it is the regime in which matter is simplest, because energy drops out and what remains can be counted exactly. The same contest arises wherever links stay made but keep changing partners, as in vitrimers~\cite{montarnal2011}, whose bonds exchange at constant connectivity, and in some biomolecular condensates~\cite{choi2020,li2012,galvanetto}. Pauling counted arrangements to explain the entropy that ice retains. In our case, a similar count determines whether matter condenses, how much gas remains on cooling, and how dense the liquid is.

\textit{Data availability}---The data and programs behind every figure and table are openly available~\cite{dataset}.

\begin{acknowledgments}
We thank Dr.~Hui Zhang for valuable discussions. We acknowledge support from the National Natural Science Foundation of China (NSFC No.~52273092) and the Interdisciplinary Integration Program (No.~2024JC042).
\end{acknowledgments}

\nocite{binder,ferrenberg,kumar,hukushima,bennett,nightingale,pirogov,giri2015}
\bibliography{references}

\clearpage
\onecolumngrid
\begin{center}\textbf{\large End Matter}\end{center}
\twocolumngrid
\renewcommand{\theequation}{A\arabic{equation}}\setcounter{equation}{0}

\textit{Appendix A: Exact solution}---Each site of the tree has $d=q-1$ children. Let $x_j$ be the weight of a branch with occupied root relative to the same branch with empty root, when the parent has occupation $j$, and write $x=x_1$. An occupied root with $k$ occupied children contributes $u\,w(k+j)$, where $w(Z)=Z^M$ and $w(0)=0$ because every arm is bound. With $D_j=\sum_k\binom{d}{k}x^k\,w(k+j)$, the sum over the children is $x_j=uD_j/(1+x_0)^d$. Dividing the two equations yields the complete solution in closed form,
\begin{equation}
\begin{gathered}
x_0=\frac{xD_0}{D_1},\qquad u=\frac{x(1+x_0)^d}{D_1},\qquad \rho=\frac{x_0+x^2}{E},\\
\frac{p}{\kB T}=d\ln(1+x_0)+\Big(1-\frac q2\Big)\ln E ,
\end{gathered}
\label{eq:tree}
\end{equation}
with $E=1+2x_0+x^2$ and $p$ the pressure per site. For two arms this gives Eq.~(\ref{eq:solution}), and for one arm $u=x(1+x)(1+dx)^d/(1+qx)^q$. The density increases with $x$, so two phases coexist if $u(x)$ has a loop. For one arm it has none, for any $q$. For two arms it has none at $q=3$ and one for every $q\ge4$ (Sec.~S2).

Weaker binding changes only the function $w$. If a bond gains the energy $J$ and an unbound arm may point in any of the $q$ directions, $w(Z)=(Z+\lambda^{-1})^M$ with $\lambda=(e^{J/\kB T}-1)/q$, also for $Z=0$ (Sec.~S1). This gives the line in Fig.~\ref{fig:gas}(b). Every arm is effectively bound when $J/\kB T\gtrsim\ln q+4$, about 6 for six neighbors.

Theories that spread the particles uniformly, among them Wertheim's first-order theory~\cite{wertheim} with abundant receptors, capture the balance between arms and particles but miss the small clusters. They therefore predict condensation for every $M>1$, whatever the number of neighbors, and leave no gas once all bonds are formed (Sec.~S2). The exact solution retains the clusters, of which the gas entirely consists.

\textit{Appendix B: Other lattices}---On the simple cubic lattice the free-energy barrier between the gas and the liquid of two-arm particles grows in proportion to the interface area~\cite{binder1982,lee}, the mark of a first-order transition (Sec.~S3). Fluctuations lower the critical temperature $\kB T_c/J$ from 0.46 to 0.34.

Equation~(\ref{eq:law}) counts the dimers. Near the activity of the network each further arm divides the weight of a dimer by about 36, but that of an open chain of three by 108 and that of a square by 81 (Sec.~S2). As arms are added, larger clusters therefore become rare, and the law becomes accurate.

In a triangle, by contrast, each arm has two possible partners, while the triangle still moves as a whole. A further arm divides its weight by only 27, which is less than for a dimer. On trees built of triangles instead of single bonds the model remains exactly solvable (Sec.~S2). With six neighbors and three arms, the triangles double the density of the gas and leave the liquid unchanged. On the triangular lattice, where triangles overlap, the gas of three arms is eight times denser than on the simple cubic lattice, and two arms no longer condense the particles (Sec.~S3).

\textit{Appendix C: Continuous space}---For hard spheres $Z_i$ becomes $\sum_jf(r_{ij})$, with $f(r)$ the weight of a partner at distance $r$. If $f=1$ up to the reach, two arms of reach $2\sigma$ give two peaks in the distribution of the density, with a barrier that grows with the box (Sec.~S4). Arms that reach only $1.35\sigma$ give a single phase, and so does one arm per particle. Figure~\ref{fig:liquid}(b) uses a smooth $f(r)$.

Equation~(\ref{eq:liquid}) follows if the particles are spread uniformly. With $v$ the volume within reach, each arm sees $\rho v$ partners and adds $-\kB T\ln(\rho v)$ to the free energy per particle, which lowers the pressure by $\rho\kB T$. What is left, $p_{\rm HS}-M\rho\kB T$, must equal the pressure of the gas, which is negligible because the density of dimers falls as $v^{1-2M}$, the continuum form of Eq.~(\ref{eq:law}). The liquid was simulated at the pressure of the gas or at zero pressure, where it is long-lived and its density differs by at most 0.2\% (Sec.~S5). Equation~(\ref{eq:liquid}) becomes exact as $v$ grows and the relative fluctuations of $Z_i$ in the liquid vanish. The line in Fig.~\ref{fig:liquid}(c) uses the Carnahan--Starling equation for $p_{\rm HS}$~\cite{carnahan1969}. About a fifth of the volume of the two-arm liquid could still take in the center of another sphere (Sec.~S5).

\textit{Appendix D: Design of the particles}---The results are robust when each receptor binds only one arm. On the simple cubic lattice three receptors per two-arm particle already bring the gas density within about 10\% of the limit of many receptors. The transition survives even with two receptors, where pairing is one to one and the gas is about three times denser (Sec.~S6).

The spacers should be stiff, so that an arm rarely binds its own particle. An arm that can do so, with weight $t$ relative to one neighbor, has $Z_i+t$ choices, and on the simple cubic lattice two arms condense for $t\lesssim0.33$ (Sec.~S6). Stiff spacers about as long as the particle satisfy this bound by a wide margin, whereas short or flexible ones do not.

Finally, the arms have to stay on their particle. Connectors that hop freely between particles act as a pair attraction, as in an Ising model~\cite{zilman2003,tlusty2000}, whereas keeping $M$ arms on each particle makes the attraction irreducibly many-body (Sec.~S1).

\end{document}


\begin{center}
{\large Supplemental Material for}\\[5pt]
{\Large\bfseries When Every Bond Is Formed: Condensation by Counting Partners}\\[6pt]
Xin Guan and Youshen Wu\\[2pt]
{\small MOE Key Laboratory for Nonequilibrium Synthesis and Modulation of Condensed Matter, School of Physics,\\ Xi'an Jiaotong University, Xi'an 710049, China}
\end{center}

\noindent Equation and figure numbers without the prefix S refer to the Letter; Eq.~(A1) is in its End Matter. Unless stated otherwise, every arm is bound, as in Eq.~(1). Numbers in parentheses give the uncertainty in the last digits. The data package, openly available through the Letter, contains the raw records, seeds and run lengths, and maps every figure and table to its data and programs. The following table shows where each statement of the Letter is derived or tested.

\begin{center}
\small
\begin{tabular}{@{}p{0.66\linewidth}l@{}}
\toprule
Statement in the Letter & Support\\
\midrule
Weight of an arrangement, Eq.~(1); weaker binding; mobile arms & Sec.~\ref{sec:clf}\\
Exact solution, Eqs.~(2), (A1); number of arms needed; uniform theories & Sec.~\ref{sec:exact}\\
Density of the gas, Eq.~(3); lattices with triangles & Secs.~\ref{sec:exact}, \ref{sec:sc}, Table~\ref{tab:arms}\\
First-order transition on the simple cubic lattice; entropies & Sec.~\ref{sec:sc}, Tables~\ref{tab:sc}, \ref{tab:budget}\\
Two phases in continuous space; concentration of the gas & Sec.~\ref{sec:continuum}, Table~\ref{tab:continuum}\\
Density of the liquid, Eq.~(4); pores & Sec.~\ref{sec:liquid}, Table~\ref{tab:liquid}\\
Number of receptors; arms that bind their own particle & Sec.~\ref{sec:conditions}, Tables~\ref{tab:receptors}, \ref{tab:self}\\
\bottomrule
\end{tabular}
\end{center}

\section{The model}
\label{sec:clf}

This section derives Eq.~(1) and its forms for weaker binding and for continuous space. It then shows why arms that stay on their particle differ from a pair attraction, defines the energetic model of Fig.~2(b), and explains why the densities of the two phases stay constant once every arm is bound.

\lead{Sum over arm orientations} On a lattice whose sites have $q$ neighbors, each of the $M$ labeled arms of a particle on site $i$ points to one neighboring site and gains the energy $J$ if that site is occupied. At fixed occupations an arm has $Z_i$ bound and $q-Z_i$ unbound orientations, so with $\beta=1/\kB T$ it contributes
\begin{equation}
q-Z_i+Z_ie^{\beta J}=q\lambda\,(Z_i+\lambda^{-1}),\qquad \lambda=\frac{e^{\beta J}-1}{q}.
\label{eq:arm}
\end{equation}
Since arms of different particles do not interact, the product over all arms is exact. With the activity $u=(q\lambda)^Me^{\beta\mu}$, where $\mu$ is the chemical potential, an arrangement has the weight $u^N\prod_i(Z_i+\lambda^{-1})^M$. Finite binding thus replaces $Z_i$ by $Z_i+\lambda^{-1}$. An isolated particle keeps the weight $u\lambda^{-M}$, which vanishes as $\lambda\to\infty$ at fixed $u$. In this limit one recovers Eq.~(1) with $Z_i\ge1$.

\lead{Continuous space} For hard spheres of diameter $\sigma$ whose arm tips are ideal, that is, may enter other cores and share partners, the weight is $(u^N/N!)\prod_i[\sum_{j\neq i}f(r_{ij})]^M$ for nonoverlapping cores, where $f(r)$ is the weight of a partner at distance $r$.

\lead{Mobile and anchored arms} Let $K$ indistinguishable ideal connectors be distributed freely among the particles, each particle offering its $Z_i$ neighbors and a self-binding option of weight $t$. The multinomial theorem gives
\begin{equation}
\sum_{M_1+\cdots+M_N=K}\ \prod_{i=1}^N\frac{(t+Z_i)^{M_i}}{M_i!}=\frac{(Nt+2P)^K}{K!},
\end{equation}
where $P$ is the number of contacts and $\sum_iZ_i=2P$. Summing over $K$ at connector fugacity $\zeta$ yields $e^{\zeta tN}\prod_{\langle ij\rangle}e^{2\zeta n_in_j}$ with occupations $n_i=0,1$. This is a nearest-neighbor pair attraction, that is, an Ising model, as found for polymers that link droplets without loops~\cite{zilman2003}.

Fixing $M_i=M$ for every particle selects one term of the sum, which gives Eq.~(1), and the pair form is lost. An open chain and a star of four particles both have three contacts and hence the same weight with mobile connectors. With two arms on every particle the chain has $1\cdot4\cdot4\cdot1=16$ assignments and the star $9\cdot1\cdot1\cdot1=9$. Nor does any other sum over pairs reproduce the count. To show this, let three neighboring sites $j$, $c$ and $k$ in a row be occupied or empty, each attached to a permanent dimer so that no particle is ever alone. Only the term $Mn_c\ln(1+n_j+n_k)$ of $\ln W$ depends on all three occupations. Its third difference is $M(\ln3-2\ln2)\neq0$, whereas that of any sum of pair terms vanishes.

\lead{The same attraction from energy} The dashed line in Fig.~2(b) belongs to a model in which the same logarithms act as energies, $E=-\epsilon\sum_in_i\ln(1+\lambda Z_i)$ at fixed $\lambda$. At the chemical potential at which the empty and the full lattice have equal grand energy, every other arrangement costs at least $\epsilon\ln[(1+\lambda q)/(1+\lambda(q-1))]$ for each bond between an occupied and an empty site, because the logarithm is concave. This is a Peierls-type bound of Pirogov--Sinai theory~\cite{pirogov}. As $T\to0$ the gas of this model therefore empties and its liquid fills the lattice. For the figure we fix $\lambda$ at the critical value $\lambda_c$ of the two-arm model on the tree and set $\epsilon=2\kB T_c$, that is, $\epsilon/J=0.921$. Both models then share the critical point and differ only in how the logarithms are weighted on cooling.

\lead{Constant densities} Since Eq.~(1) contains no temperature, its two phases coexist at a fixed activity $u_*$ with fixed densities. The gas has a finite density because a dimer has the weight $u^2$ at each of its positions, and the liquid does not fill the lattice because a vacancy has a finite weight, Eq.~(\ref{eq:vacancy}). In phase $b$ an arrangement has the probability $u^N/\Xi_b$, with $\Xi_b$ the partition function of that phase, so the entropy per particle is $s_b/\kB=\beta p/\rho_b-\ln u$ with $p$ the pressure per site. At coexistence the phases share $p$ and $u$, hence $s_{\rm gas}-s_{\rm liq}=\kB\beta p(1/\rgas-1/\rliq)>0$.

\section{Exact solutions}
\label{sec:exact}

This section solves the model on trees. It derives Eqs.~(A1) and (2), proves that one arm never condenses the particles and that two arms do from $q=4$ on, and compares the result with theories that spread the particles uniformly. It then derives Eq.~(3) and solves the model on a tree built of triangles.

\lead{Bethe lattice} On a tree whose sites have $q$ neighbors every site has one parent and $d=q-1$ children. The weight of the branch below a site depends on the occupation of the parent only through the root of the branch: if the root is occupied, its $Z$ counts the occupied children and the parent. Let $x_j$ be the weight of the branch with occupied root relative to the same branch with empty root, when the parent has occupation $j\in\{0,1\}$, and write $x=x_1$.

An empty root contributes no factor of its own, and its children see an empty parent, so the branch has the weight $(1+x_0)^d$ relative to empty children. An occupied root with $k$ occupied children contributes $u\,w(k+j)$, and since its children see an occupied parent, each occupied child contributes $x$. Hence
\begin{equation}
x_j=\frac{u\,D_j}{(1+x_0)^d},\qquad D_j=\sum_{k=0}^{d}\binom{d}{k}x^k\,w(k+j).
\label{eq:branch}
\end{equation}
With every arm bound, $w(Z)=Z^M$ and $w(0)=0$: an occupied site whose parent is empty must have an occupied child, which is how the tree enforces $Z_i\ge1$ exactly. At finite binding strength $w(Z)=(Z+\lambda^{-1})^M$. Dividing the two equations eliminates $u$ and gives $x_0$ and $u$ of Eq.~(A1) as explicit functions of $x$. A lattice bond has the weights $1$, $x_0$, $x_0$ and $x^2$ for its four occupations, which sum to $E=1+2x_0+x^2$ and give $\rho=(x_0+x^2)/E$. The pressure per site is $\beta p=\ln Z_{\rm site}-(q/2)\ln E$, with $Z_{\rm site}$ the total weight of a site and its $q$ branches.

Coexisting phases have equal $p$ at a common $u$, and the critical point follows from $\partial_{\ln x}\ln u=\partial^2_{\ln x}\ln u=0$. For $M=2$ and $q=6$ the phases coexist at $u_*=0.023226$ with $\rgas=0.01046$ and $\rliq=0.7183$. At finite binding strength the critical point lies at $\lambda_c=1.2968$, or $\kB T_c/J=0.460$ [line in Fig.~2(b)].

\lead{One and two arms} With every arm bound the sums in Eq.~(\ref{eq:branch}) can be carried out. For $M=1$ they are $D_0=dx(1+x)^{d-1}$ and $D_1=(1+qx)(1+x)^{d-1}$, so that $1+x_0=(1+x)(1+dx)/(1+qx)$. This gives $u_1=x(1+x)(1+dx)^d/(1+qx)^q$ and $\rho_1/(1-\rho_1)=qx^2/(1+dx)$. The slope
\begin{equation}
\frac{d\ln u_1}{d\ln x}=\frac{x}{1+x}+\frac{q}{1+qx}-\frac{d}{1+dx}
\end{equation}
is positive for all $x>0$, because $a/(1+ax)$ increases with $a$ and $q>d$. The activity therefore increases with $x$ without a loop, and one arm never condenses the particles, for any $q$.

For $M=2$ the sums are $D_0=dx(1+dx)(1+x)^{d-2}$ and $D_1=P(1+x)^{d-2}$, and $1+x_0=(1+x)A/P$ with
\[
A=1+(3d+1)x+d^2x^2,\qquad P=1+(3d+2)x+q^2x^2 .
\]
This gives $u_2=x(1+x)^2A^d/P^q$, which is Eq.~(2), and $\rho_2/(1-\rho_2)=qx^2(1+qx)/A$. Both densities increase with $x$. The slope of the activity is
\begin{equation}
\frac{d\ln u_2}{d\ln x}=1+\frac{2x}{1+x}+\frac{d\,x}{A}\frac{dA}{dx}-\frac{q\,x}{P}\frac{dP}{dx}.
\end{equation}
For $q=3$ it has the sign of $1+8x+10x^2-12x^3+29x^4+36x^5$, which is positive for all $x>0$, so $u_2(x)$ has no loop. For larger $q$ the activity still rises for small and for large $x$, but at $x=2/d$ its slope is
\begin{equation}
\frac{d+6}{d+2}+\frac{2d(7d+1)}{11d+2}-\frac{2(d+1)(7d^2+10d+4)}{11d^2+12d+4}=-\frac{91d^4-160d^3-264d^2-128d-16}{(d+2)(11d+2)(11d^2+12d+4)},
\label{eq:loop}
\end{equation}
which is negative for every $d\ge3$. Two arms thus condense the particles for every $q\ge4$.

\lead{Strong binding} At finite binding strength the gas is denser than in the limit $\lambda\to\infty$. For two arms and $q=6$ the exact excess is 25\% at $\lambda=20$, close to the 29\% of the simulations (Table~\ref{tab:sc}), and falls as $1/\lambda$ beyond. It drops below 10\% at $\lambda=46$, that is, at $\beta J=\ln q+3.8$; for all $q$ from 5 to 24 this value lies between $\ln q+3.8$ and $\ln q+3.9$. At $\lambda=130$, where $\kB T/J=0.15$, it is 3.5\%, compared with 4(1)\% in the simulations, so that the gas has almost reached its limit.

\lead{Uniform particles} The simplest theory spreads the particles uniformly, so that $Z_i$ becomes $q\rho$. The free energy $F$ of $V$ sites and the pressure per site are then
\begin{equation}
\frac{\beta F}{V}=(1-M)\rho\ln\rho+(1-\rho)\ln(1-\rho)-M\rho\ln q,\qquad \beta p=-\ln(1-\rho)-M\rho .
\label{eq:uniform}
\end{equation}
For every $M>1$ the free energy is concave at low density and the pressure is negative up to the density at which $-\ln(1-\rho)=M\rho$. A liquid of this density then coexists with an empty lattice. The estimate thus predicts condensation for any $M>1$ and leaves no gas. The reason lies in the entropy $\kB M\ln(q\rho)$ that it assigns to the choice of partners. Below $\rho=1/q$ this entropy is negative, which is impossible for a bound particle: the estimate lacks the clusters that take the place of the uniform gas.

Wertheim's first-order theory~\cite{wertheim} contains the same approximation. If acceptor sites are abundant, almost all of them stay free, and the bonding free energy per particle becomes $-M\ln(1+\rho K)$, where $K$ is the number of acceptors per particle times the bonding volume, weighted by the Boltzmann factor of the bond. The uniform estimate at finite binding strength gives the same expression with $K=\lambda q$. Being first order, the theory leaves out closed bond paths. Every finite cluster whose arms are all bound contains one, because $N$ particles with $M\ge1$ arms form $MN\ge N$ bonds, more than the $N-1$ of a tree. The Bethe lattice keeps these clusters, because its tree of sites allows several bonds between neighbors.

\lead{Many arms: the density of the gas} In the liquid a vacancy removes the weight $u\,q^M$ of a particle and leaves each arm of its $q$ neighbors $q-1$ choices, so its relative weight is
\begin{equation}
w_v=\frac{(1-1/q)^{qM}}{u\,q^M}.
\label{eq:vacancy}
\end{equation}
At $u=q^{-M}$ this is small for many arms, and the liquid has the pressure $\beta p\simeq\ln(uq^M)$ up to corrections of the order of $w_v$. The pressure of the gas is of the order of its small density. Coexistence therefore requires $u_*q^M\to1$. In the gas a cluster $\mathcal C$ has the weight $\prod_{i\in\mathcal C}uZ_i^M$, which at this activity becomes
\begin{equation}
\prod_{i\in\mathcal C}\Big(\frac{Z_i}{q}\Big)^{M} .
\label{eq:cluster}
\end{equation}
Each added arm reduces it by the factor $\prod_iq/Z_i$, the choices that the sites of the cluster lack compared with the network. At $q=6$ this factor is 36 for a dimer, 108 for an open chain of three and 81 for a square, but only 27 for a triangle. On the Bethe lattice the dimer has the smallest factor and dominates for many arms. With $q/2$ positions per site, $\rgas\to q\,q^{-2M}$, which is Eq.~(3). Chains of three are rarer by the factor $\tfrac32(q-1)(2/q)^M$.

\lead{A tree of triangles} Replace the bonds of the Bethe lattice by triangles that share only single sites and form a tree. Each site belongs to three triangles and has $q=6$ neighbors. Let $r_m$ be the weight, relative to an empty site, of a site being occupied together with all that is attached to it through its other two triangles, given that it has $m$ occupied neighbors in the triangle considered. Summing over the occupations of the other two sites gives $e=1+2r_0+r_1^2$ if the root is empty, and $o_0=1$, $o_1=2r_1$ and $o_2=r_2^2$ if it is occupied with $k$ occupied neighbors in the triangle. With $A^{(c)}$ the $c$-fold convolution of $o_k/e$,
\begin{equation}
r_m=u\sum_kA^{(2)}_k\,w(k+m),\qquad \frac{\rho}{1-\rho}=u\sum_kA^{(3)}_k\,w(k).
\label{eq:cactus}
\end{equation}
For three arms the triangles raise the density of the gas from $1.588\times10^{-4}$ to $3.359\times10^{-4}$, whereas the activity at coexistence ($u_*q^3=0.9546$ instead of 0.9539) and the density of the liquid (0.9418 instead of 0.9415) hardly change. The network is thus hardly affected, whereas its competitor becomes stronger.

\section{Lattice simulations}
\label{sec:sc}

This section supports the simulation results on lattices with six neighbors: two arms on the simple cubic (SC) lattice, the third arm needed on the triangular lattice, and the gas of three and four arms [Fig.~2(c)].

\begin{figure}[ht]
\centering
\includegraphics[width=0.97\linewidth]{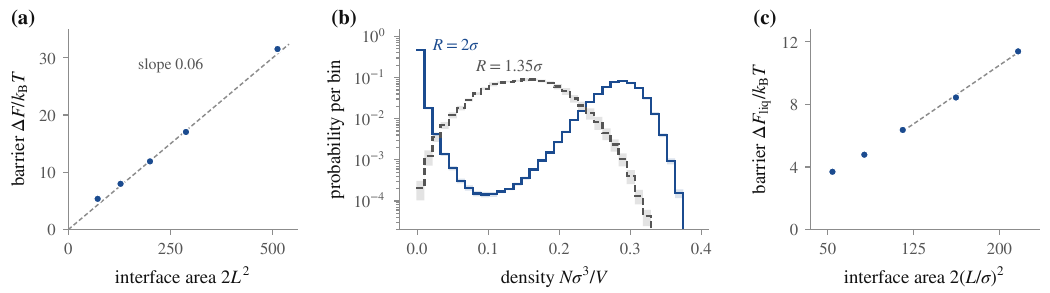}
\caption{Two phases on the lattice and in continuous space. (a)~Two arms on the SC lattice: barrier between the coexisting phases versus the area of two interfaces; dashed, guide of slope 0.06. (b)~Hard spheres with two arms and the step kernel (Sec.~\ref{sec:continuum}): distribution of the density in a cube of side $7.6\sigma$, with jackknife errors (shading), for $R=2\sigma$ at equal weights of the two peaks and for $R=1.35\sigma$ at maximal number fluctuations. (c)~The same spheres, $R=2\sigma$: barrier from the peak of the liquid; the line fits the three largest boxes.}
\label{fig:phases}
\end{figure}

\lead{Coexistence} Single-site flips and joint flips of neighboring pairs are accepted with the change of $u^N\prod_iZ_i^M$. Harmonic umbrella windows in $N$ span the gas and the liquid, neighboring windows exchange configurations~\cite{hukushima}, and the histograms are combined~\cite{ferrenberg,kumar} and reweighted to equal weights of the two peaks of the distribution $P(N)$. The free-energy barrier
\begin{equation}
\Delta F/\kB T=\ln\big[\sqrt{P_{\rm gas}^{\max}P_{\rm liq}^{\max}}\,/P^{\min}\big]
\label{eq:barrier}
\end{equation}
grows in proportion to the area $2L^2$ of the two interfaces in a periodic box of side $L$ [Fig.~\ref{fig:phases}(a)], as for first-order coexistence~\cite{binder1982,lee}. Beyond $L=8$ the densities do not depend on the size of the box (Table~\ref{tab:sc}). Independent runs in each phase at $L=16$ refine the density of the gas (Table~\ref{tab:budget}).

\begin{table}[ht]
\centering
\caption{Coexistence of two-arm particles on the SC lattice. Top: every arm bound, versus box size; at $L=16$ the activity at coexistence is $u_*=0.0232480(63)$. Bottom: finite binding strength, $L=12$ [circles in Fig.~2(b)].}
\label{tab:sc}
\small
\begin{tabular}{@{}cccccc@{}}
\toprule
$\lambda$ & $\kB T/J$ & $L$ & $\rgas$ & $\rliq$ & $\Delta F/\kB T$\\
\midrule
$\infty$ & 0 & 6 & 0.02295(42) & 0.69526(32) & 5.376(28)\\
$\infty$ & 0 & 8 & 0.02083(19) & 0.6972(9) & 8.00(3)\\
$\infty$ & 0 & 10 & 0.02057(28) & 0.69827(22) & 11.92(7)\\
$\infty$ & 0 & 12 & 0.02057(17) & 0.6975(4) & 17.06(7)\\
$\infty$ & 0 & 16 & 0.0209(4) & 0.6979(4) & 31.54(13)\\
\midrule
130 & 0.1501 & 12 & 0.0214(2) & 0.6946(8) & 16.40(21)\\
20 & 0.2085 & 12 & 0.0265(4) & 0.6790(4) & 13.99(30)\\
10 & 0.2433 & 12 & 0.0348(3) & 0.6555(4) & 10.89(5)\\
6 & 0.2769 & 12 & 0.0502(4) & 0.6204(6) & 7.25(13)\\
4 & 0.3107 & 12 & 0.0853(8) & 0.5575(10) & 3.65(6)\\
\bottomrule
\end{tabular}
\end{table}

\lead{Two arms on the triangular lattice} To decide whether two arms suffice on a lattice, we replace $M$ in Eq.~(1) by a real exponent $\alpha$ and locate the smallest $\alpha$ that condenses the particles. At each $\alpha$ we maximize $\mathrm{Var}(N)$ over $u$ and evaluate the Binder cumulant $U_4=1-\langle\delta N^4\rangle/(3\langle\delta N^2\rangle^2)$~\cite{binder}; the threshold is where the curves of different box sizes cross. On the SC lattice it lies at $1.810(5)$ ($L=16$ and 20), below two. On the triangular lattice it lies at $2.361(5)$ ($L=32$ and 48), above two, and transfer-matrix crossings on infinite strips~\cite{nightingale} give 2.350--2.353. Different methods and size pairs differ by about 0.02. Two arms therefore suffice on the first lattice and not on the second, where three arms do (Table~\ref{tab:arms}). The same crossing at finite binding strength ($L=12$ and 16) gives the critical temperature $\kB T_c/J=0.3389(8)$ of two arms on the SC lattice, against 0.460 on the tree.

\lead{Entropies} The entropy of choice per particle is $\kB M\langle\sum_i\ln Z_i\rangle/\langle N\rangle$ in each phase, and the entropy of position is the remainder of $s_b$ (Sec.~\ref{sec:clf}). The pressure needed for $s_b$ follows from Bennett reweighting~\cite{bennett} across 17 activities of the gas, anchored at the probability of an empty box at $u=0.002$; at coexistence $\beta p=0.004286(15)$ per site. From the gas to the liquid the entropy of choice rises by $1.818(5)\,\kB$ and the entropy of position falls by $2.019(7)\,\kB$ (Table~\ref{tab:budget}). The difference equals $\beta p(1/\rgas-1/\rliq)=0.202(2)$, as required by equal pressure and activity (Sec.~\ref{sec:clf}). This is the entropy that the remaining gas gains when one particle joins the liquid at fixed total volume, because it then expands by $1/\rgas-1/\rliq=47$ sites. At coexistence the total entropy thus stays the same; in a denser gas it rises, and the particles condense. The Letter quotes the exact values on the Bethe lattice, where $\beta p=0.00326$: a rise by $2.473\,\kB$, a fall by $2.780\,\kB$, and a difference of $0.307\,\kB$ from 94 sites.

\begin{table}[ht]
\centering
\caption{Entropy per particle in units of $\kB$ in the coexisting phases of two-arm particles: SC lattice, $L=16$, eight independent chains per phase, and exact values on the Bethe lattice with $q=6$.}
\label{tab:budget}
\small
\begin{tabular}{@{}lcccc@{}}
\toprule
& \multicolumn{2}{c}{Simulation} & \multicolumn{2}{c}{Bethe lattice}\\
& Gas & Liquid & Gas & Liquid\\
\midrule
Density & 0.02063(20) & 0.69759(47) & 0.0105 & 0.718\\
Choice & 1.1913(52) & 3.00904(68) & 0.555 & 3.027\\
Position & 2.7780(69) & 0.75864(92) & 3.519 & 0.740\\
Total & 3.969(9) & 3.768(1) & 4.074 & 3.767\\
\bottomrule
\end{tabular}
\end{table}

\lead{Three and four arms} Since the barrier between the phases is then too high to be crossed, we determine the activity at coexistence from the pressures. Since $\partial\beta p/\partial\ln u=\rho$, the liquid has
\begin{equation}
\beta p(u)=\ln(uq^M)+\int_{\ln u}^{\infty}(1-\rho)\,d\ln u' ,
\end{equation}
measured downward from the full lattice; the tail beyond $\ln(uq^M)=5$ follows from Eq.~(\ref{eq:vacancy}). Ten activities per integral are simulated. The pressure of the gas, below $10^{-3}$ per site, is neglected, which shifts $u_*$ by less than 0.1\%. The density of the gas is then measured in a separate larger box at $u_*$. For two arms on the SC lattice, with the known pressure of the gas included, the method gives $u_*=0.02324$, $\rgas=0.0206(2)$ and $\rliq=0.697$, in agreement with Table~\ref{tab:sc}.

Table~\ref{tab:arms} lists the results. The liquids are nearly identical on all lattices, but the densities of the gas differ by up to a factor of ten. For two arms the dimers are a minority, whereas from three arms on they hold most of the gas on the Bethe and SC lattices, in line with Eq.~(3). The shares are calculated from $u_*$ and $\rgas$. The dimers alone have the density $q\,u_*^2$, which is $(u_*q^M)^2$ times the law, that is, 0.70, 0.91 and 0.97 of it for two, three and four arms on the SC lattice; larger clusters make up the rest. On the triangular lattice triangles and larger clusters take over, in which the arms have a choice.

\begin{table}[ht]
\centering
\caption{Coexistence for $M$ arms at $q=6$. Bethe lattice: exact. Lattices: simulation, two independent runs (liquid boxes of 1000 and 1024 sites for the SC and triangular lattices; gas boxes at least ten times larger). Two arms: SC from Table~\ref{tab:budget}. Last columns: approximate shares of the gas particles in dimers and triangles, with the gas treated as an ideal gas of clusters (dashes: no triangles on the lattice).}
\label{tab:arms}
\small
\begin{tabular}{@{}llcccccc@{}}
\toprule
&&&&&& \multicolumn{2}{c}{share of $\rgas$ in}\\
$M$ & Lattice & $u_*q^M$ & $\rgas$ & $\rgas/q^{1-2M}$ & $\rliq$ & dimers & triangles\\
\midrule
2 & Bethe & 0.8361 & $1.046\times10^{-2}$ & 2.26 & 0.7183 & 0.31 & ---\\
  & SC & 0.8369(2) & $2.063(20)\times10^{-2}$ & 4.46 & 0.6976 & 0.16 & ---\\
3 & Bethe & 0.9539 & $1.588\times10^{-4}$ & 1.24 & 0.9415 & 0.74 & ---\\
  & SC & 0.9540(1) & $1.97(5)\times10^{-4}$ & 1.53 & 0.942 & 0.59 & ---\\
  & triangular & 0.9550(1) & $1.56(3)\times10^{-3}$ & 12.1 & 0.941 & 0.08 & 0.17\\
4 & Bethe & 0.9860 & $3.820\times10^{-6}$ & 1.07 & 0.9842 & 0.91 & ---\\
  & SC & 0.9861(1) & $4.2(3)\times10^{-6}$ & 1.19 & 0.984 & 0.82 & ---\\
  & triangular & 0.9863(1) & $2.6(2)\times10^{-5}$ & 7.4 & 0.985 & 0.13 & 0.41\\
5 & Bethe & 0.9955 & $1.015\times10^{-7}$ & 1.02 & 0.9953 & 0.97 & ---\\
\bottomrule
\end{tabular}
\end{table}

\section{Continuous space}
\label{sec:continuum}

This section shows that hard spheres with two arms separate into a gas and a liquid without a lattice when the arms reach far enough.

\lead{Reach} For hard spheres with two arms, all bound, the step kernel $f(r)=1$ for $\sigma\le r<R$ lets an arm bind any particle within its reach $R$. The smooth kernel used in Fig.~3(b) is the fraction of a capture ball of radius $0.2\sigma$, centered on the partner, that lies within reach $\tilde R$ of the host. Distributions of $N$ follow from umbrella windows, normalized by the weight of the empty box and the exact weights of dimers and trimers.

Two arms of reach $R=2\sigma$ give separate peaks for the gas and the liquid [Fig.~\ref{fig:phases}(b)]. The barrier, $\Delta F_{\rm liq}=\ln(P_{\rm liq}^{\max}/P^{\min})$, measured from the peak of the liquid because empty boxes dominate the gas, grows with the size of the box [Fig.~\ref{fig:phases}(c), Table~\ref{tab:continuum}]. By contrast, a short reach, $R=1.35\sigma$, gives a single broad peak.

\begin{table}[ht]
\centering
\caption{Two arms in continuous space: densities of the two phases at equal weights and barrier from the peak of the liquid.}
\label{tab:continuum}
\small
\begin{tabular}{@{}lccccc@{}}
\toprule
System & $L/\sigma$ & $u_*$ & $\rgas\sigma^3$ & $\rliq\sigma^3$ & $\Delta F_{\rm liq}/\kB T$\\
\midrule
step, $R=2\sigma$ & 5.2  & 0.002620(3) & 0.00179(6)  & 0.28377(61) & 3.69(5)\\
     & 6.4  & 0.002638(6) & 0.00179(16) & 0.2809(11)  & 4.79(15)\\
     & 7.6  & 0.002623(7) & 0.00155(5)  & 0.28272(19) & 6.37(16)\\
     & 9.0  & 0.002636(5) & 0.00149(12) & 0.27929(38) & 8.44(17)\\
     & 10.4 & 0.002632(5) & 0.00132(12) & 0.27890(45) & 11.39(26)\\
smooth, $\tilde R=2.2\sigma$ & 6.4 & 0.001475(3) & 0.000328(7) & 0.29789(73) & 7.45(2)\\
       & 7.6 & 0.001481(2) & 0.000313(7) & 0.29694(74) & 10.17(16)\\
\bottomrule
\end{tabular}
\end{table}

In elongated boxes of $8\sigma\times8\sigma\times24\sigma$ two arms with $\tilde R=2.2\sigma$ form a slab of liquid [Fig.~3(b)]. For its profile each configuration is shifted along the box so that its longest density wave is centered. With $\tilde R=1.35\sigma$ the amplitude of this wave falls in proportion to $N^{-1/2}$ as the box grows, from 0.303(5) at a width of $8\sigma$ to 0.108(2) at $16\sigma$, as expected for the fluctuations of a single phase. With $\tilde R=2.2\sigma$ it stays between 1.14 and 1.16, because two phases coexist. One arm of reach $2.2\sigma$ stays nearly uniform.

The density of the gas decreases with box size (Table~\ref{tab:continuum}). These simulations establish coexistence. Since the gas holds about 1.5 particles on average even in the largest box, its bulk density is measured in separate boxes without a liquid. Four runs each at $u=0.00263$ give $\rgas\sigma^3=0.00141(4)$ for $L=12\sigma$ and $0.00140(3)$ for $L=24\sigma$. For $\sigma=10$~nm this is 2.3~$\mu$M, against 0.46~mM in the liquid.

\section{Density and pores of the liquid}
\label{sec:liquid}

This section derives Eq.~(4) for the density of the liquid, tests it in simulations at constant pressure and measures the pores between the spheres.

\lead{Derivation} Let $v=\tfrac{4\pi}{3}(R^3-\sigma^3)$ be the volume within reach of an arm. If the particles are spread uniformly, $Z_i$ becomes $\rho v$, and the free energy per particle and the pressure are
\begin{equation}
\frac{\beta F}{N}=\ln(\rho\sigma^3)-1+a_{\rm ex}(\phi)-M\ln(\rho v),\qquad
\frac{\beta p}{\rho}=\frac{\beta p_{\rm HS}(\phi)}{\rho}-M ,
\label{eq:liquid}
\end{equation}
with $a_{\rm ex}$ the excess free energy per particle of hard spheres in units of $\kB T$ and $\phi=\pi\rho\sigma^3/6$. Every arm lowers the pressure by $\rho\kB T$, the pressure of an ideal gas of the same density, as each bond does in mean-field theories of associating polymers~\cite{semenov1998}. At coexistence the pressure equals that of the gas, which is small: the liquid fixes $u_*\propto v^{-M}$, and the density of dimers is $vu_*^2\propto v^{1-2M}$, the continuum form of Eq.~(3). What remains is Eq.~(4). For $M=1$ its only solution is $\phi=0$: the pull of one arm just cancels the ideal-gas pressure of its particle. The reach has dropped out, because it enters the free energy per particle only through the constant $M\ln v$. For long reach this picture of the liquid becomes exact, because the mean of $\ln Z_i$ differs from $\ln(\rho v)$ by a term of order $1/(\rho v)$. In the gas, where an arm has few partners, clusters take its place.

The same balance determines the liquid on a lattice, where particles without arms have the pressure $\beta p=-\ln(1-\rho)$. Equation~(\ref{eq:uniform}) at zero pressure thus reads $-\ln(1-\rho)/\rho=M$, the lattice form of Eq.~(4). This gives $\rho=0.797$, 0.940 and 0.980 for two, three and four arms, compared with the exact values 0.718, 0.941 and 0.984 on the Bethe lattice with $q=6$ (Table~\ref{tab:arms}), within 11\% for two arms and 1\% for more. The liquid is denser on the lattice because hard spheres reach twice the ideal-gas pressure at a packing fraction of 0.16, whereas a lattice gas does so only when 80\% of the sites are occupied.

\lead{Simulations} We test Eq.~(4) at constant pressure. Displacements of single particles and changes of the volume are accepted according to the full weight $\prod_iZ_i^M$ with $Z_i\ge1$, for $N=256$ particles ($N=500$ for three and more arms at $R=4\sigma$). Since the gas is very dilute, we set the pressure to zero. The volume is then unbounded and the final state is a fully evaporated gas, so that we measure the density of the liquid branch as long as it lasts. Only for two arms at $R=2\sigma$ do we use $\beta p\sigma^3=7\times10^{-4}$, the pressure of a gas of dimers at the density of the gas, which compresses the liquid by about 0.2\%. At each state four independent runs start between 15\% below and 15\% above the density of Eq.~(4). Without arms the program gives $\phi=0.2994(6)$ at $\beta p\sigma^3=2.277$, where the Carnahan--Starling equation gives 0.300. For two arms at $R=2\sigma$ it gives $\rho\sigma^3=0.278(2)$, in agreement with Table~\ref{tab:continuum}.

Table~\ref{tab:liquid} confirms Eq.~(4). From $R=3\sigma$ on, all simulations agree with it within 1\%. At shorter reach they deviate by up to 4\% with either sign, because the neighbors of a sphere form shells, so that their number within reach is not exactly proportional to the density. The one larger deviation, 9\%, occurs for two arms at $R=2\sigma$, where an arm has on average only 9.9 potential partners. Two arms of reach $1.5\sigma$ do not hold a liquid together, and all four runs evaporated. The reach thus decides whether a liquid forms, but changes its density by only a few percent, whereas a third arm raises it by half. In all other states the liquid lasted for the whole length of all four runs, $6\times10^4$ to $8.5\times10^4$ sweeps for $N=256$ and $3\times10^4$ to $4\times10^4$ for $N=500$, without systematic drift. A pressure of $7\times10^{-4}\,\kB T/\sigma^3$ would raise the density by at most 0.2\% according to Eq.~(\ref{eq:liquid}). Coexistence was simulated for two arms (Sec.~\ref{sec:continuum}); for more arms Table~\ref{tab:liquid} gives the density of the liquid alone. In all runs that kept a liquid the global orientational order $Q_6$ stayed small (0.03--0.05), as in a disordered system.

\begin{table}[ht]
\centering
\caption{Packing fraction of the liquid of hard spheres with $M$ arms: Eq.~(4) with the Carnahan--Starling equation~\cite{carnahan1969}, and simulations for several reaches $R$. For two arms at $R=1.5\sigma$ the liquid evaporates.}
\label{tab:liquid}
\small
\begin{tabular}{@{}lcccccc@{}}
\toprule
&& \multicolumn{5}{c}{simulation, $R/\sigma$}\\
$M$ & Eq.~(4) & 1.5 & 2 & 2.5 & 3 & 4\\
\midrule
2 & 0.1607 & --- & 0.1456(11) & 0.1591(8) & 0.1604(5) & 0.1591(6)\\
3 & 0.2451 & 0.2508(15) & 0.2360(8) & 0.2488(5) & 0.2447(6) & 0.2447(9)\\
4 & 0.3013 & 0.3085(6) & 0.2924(7) & 0.3065(8) & 0.3005(8) & 0.3001(13)\\
6 & 0.3752 & 0.3649(5) & 0.3751(15) & 0.3748(14) & 0.3748(8) & 0.3738(7)\\
\bottomrule
\end{tabular}
\end{table}

\lead{Pores} We measured the share of the volume that could take in the center of one more sphere of diameter $\sigma$. In archived slabs of two-arm particles with reach $R=2\sigma$ (inner layer of thickness $4\sigma$, eight runs), where the spheres fill 15\% of the volume, it is $0.19(1)$ and $0.21(1)$ in boxes of width $8\sigma$ and $10\sigma$. In 83(6)\% and 90(2)\% of the cases examined these pores connect opposite sides of the box. In the simulations of Table~\ref{tab:liquid} the share is 0.23 for two arms at $R=2\sigma$ and 0.17--0.18 at larger reach. As arms are added, the pores close, and at $R=2\sigma$ the share falls to 0.04 for three arms and 0.01 for four.

Hard spheres without arms leave 0.17 to 0.21 of the volume open at the same densities, 1 to 11\% less than the two-arm liquids. The pores thus come with the low density, at which two arms hold the spheres together without external pressure. They lie between the particles, whereas in the systems known as porous liquids the cavities are built into the molecules~\cite{giri2015}.

\section{Robustness and design of the particles}
\label{sec:conditions}

This section shows that the results are robust when a partner accepts a limited number of arms, and which spacers keep an arm from binding its own particle.

\lead{Number of receptors} Let each particle carry $n$ receptors that each bind one arm. Then $k$ arriving arms can be seated in $n!/(n-k)!$ ways. Dividing by $n^k$, which only rescales $u$, gives a receiving particle the weight
\begin{equation}
g(k)=\frac{n!}{(n-k)!\,n^k},
\label{eq:receptors}
\end{equation}
which tends to 1 as $n\to\infty$. The choices of different particles now constrain each other, but the tree can still be solved exactly. Let $m_1(s,r)$ be the weight of the branch below an occupied site when $s$ arms go from this site to its parent and $r$ arms come back, and let $m_0$ be the weight if the site is empty. Then $m_0\propto[m_0+m_1(0,0)]^d$ and
\begin{equation}
m_1(s,r)\propto u\,\frac{M!}{s!}\sum_{o_1+\cdots+o_d=M-s}\ \sum_{a_1,\ldots,a_d}g\Big(r+\sum_{k=1}^{d}a_k\Big)\prod_{k=1}^{d}\frac{m_1(a_k,o_k)+m_0\,\delta_{a_k0}\delta_{o_k0}}{o_k!},
\label{eq:bp}
\end{equation}
where $o_k$ arms go to child $k$ and $a_k$ arms come back from it. Densities and pressure follow as in Sec.~\ref{sec:exact}.

In the simulations a state is an occupation pattern with a partner for every arm, of weight $u^N\prod_ig(k_i)$. Moves give one arm a new partner, insert or remove one particle, or insert or remove a neighboring pair; on a $2^3$ torus the sampled $P(N)$ agrees with exact enumeration. The activity at coexistence follows from equal weights of the two peaks at $L=8$, the densities from four runs in each phase at $L=12$. For $n=\infty$ the procedure reproduces Table~\ref{tab:sc}. At $n=M=2$ every receptor is taken. The sampler then rearranges arms along closed paths, inserts and removes mutually bound dimers, and translates bonded clusters; exact enumeration of small boxes checks it.

The limit of many receptors is reached early (Table~\ref{tab:receptors}). On the SC lattice the density of the gas stays within about 10\% of its limit down to $n=3$. At $n=2$, where arms and receptors pair one to one, it is 3.3 times higher (3.6 times on the tree). The transition survives, since the barrier grows from $2.1$ to $26.4\,\kB T$ between $L=4$ and 12.

\begin{table}[ht]
\centering
\caption{Two-arm particles with $n$ receptors that each bind one arm: coexistence on the Bethe lattice with $q=6$ (exact) and on the SC lattice. SC entries for $n=\infty$ are those of $L=16$.}
\label{tab:receptors}
\small
\begin{tabular}{@{}cccc|ccc@{}}
\toprule
& \multicolumn{3}{c|}{Bethe lattice} & \multicolumn{3}{c}{simulation, SC}\\
$n$ & $u_*$ & $\rgas$ & $\rliq$ & $u_*$ & $\rgas$ & $\rliq$\\
\midrule
$\infty$ & 0.02323 & 0.01046 & 0.7183 & 0.023248(6) & 0.02063(20) & 0.69759(47)\\
6 & 0.03322 & 0.01058 & 0.7340 & 0.03324(5) & 0.0186(3) & 0.7150(12)\\
4 & 0.04160 & 0.01109 & 0.7414 & 0.04154(5) & 0.0191(3) & 0.7234(12)\\
3 & 0.05487 & 0.01211 & 0.7484 & 0.05463(5) & 0.0211(4) & 0.7290(20)\\
2 & 0.16346 & 0.03737 & 0.7690 & 0.16211(4) & 0.06907(16) & 0.7499(4)\\
\bottomrule
\end{tabular}
\end{table}

\lead{Arms that bind their own particle} If an arm may also bind receptors of its own particle, with weight $t$ relative to one neighbor, it contributes $Z_i+t$ instead of $Z_i$. This is Eq.~(\ref{eq:arm}) with $\lambda^{-1}$ replaced by $t$. Two phases therefore exist for $t<1/\lambda_c$, where $\lambda_c$ is the critical value of $\lambda$: for $t<0.771$ on the tree with $q=6$ (Sec.~\ref{sec:exact}), and for $t<0.331(2)$ on the SC lattice, from $\kB T_c/J=0.3389(8)$ (Sec.~\ref{sec:sc}).

To estimate $t$, let the free tip of a spacer have a given density around its host, and let it bind to any particle, its own or a neighbor, with the energy gain $Jh(y)$, where $y$ is the distance from the center of that particle. The affinity $h$ rises smoothly from 0 to 1 between $y=0.43\sigma$ and $0.52\sigma$ and returns to 0 between $0.64\sigma$ and $0.75\sigma$ (cubic switches), a shell around the surface. The weight of the own particle relative to one neighbor at distance $r$ is $t=K_{\rm self}/K(r)$, where each $K=\langle e^{\beta Jh}-1\rangle$ is an average over the free tip. Table~\ref{tab:self} gives its range for neighbors between contact and $r=2\sigma$. Short stiff spacers and flexible (Gaussian) ones give $t$ of order one or larger. For stiff spacers $t$ falls steeply with length. At $\ell_0=1.46$, where the tip lies about one particle diameter from the surface of its host, it is below $0.01$ throughout, more than thirty times below the bound for the SC lattice.

\begin{table}[ht]
\centering
\caption{Weight $t$ of binding the own particle relative to one neighbor at $r=\sigma$ to $2\sigma$ (smallest and largest value) at $\beta J=7$. Density of the free tip at distance $\ell$ from its host: stiff, $\propto e^{-9(\ell/\sigma-\ell_0)^2}$; flexible, $\propto e^{-3\ell^2/(2b^2)}$.}
\label{tab:self}
\small
\begin{tabular}{@{}lccccccc@{}}
\toprule
& \multicolumn{4}{c}{stiff, $\ell_0$} & \multicolumn{3}{c}{flexible, $b/\sigma$}\\
& 0.9 & 1.1 & 1.2 & 1.46 & 0.9 & 1.46 & 3\\
\midrule
$t$, smallest & 0.96 & 0.19 & 0.07 & 0.003 & 3.2 & 1.8 & 1.2\\
$t$, largest & 70 & 2.8 & 0.55 & 0.006 & 180 & 11 & 1.9\\
\bottomrule
\end{tabular}
\end{table}

\setlength{\bibsep}{0pt}
\bibliographystyle{apsrev4-2}
\makeatletter\immediate\write\@auxout{\string\citation{apsrev42Control}}\makeatother
{\footnotesize\bibliography{smControl,references}}